\documentclass[11pt,letterpaper]{article}
\usepackage[margin=1in]{geometry}
\usepackage[T1]{fontenc}
\usepackage[utf8]{inputenc}
\usepackage{aliascnt} 
\usepackage{lmodern}
\usepackage{microtype}
\usepackage{amsmath,amssymb,amsthm,mathtools}
\usepackage{booktabs,array,tabularx,enumitem}
\usepackage{xcolor,tikz}
\usetikzlibrary{arrows.meta,calc}
\usepackage{algorithm}
\usepackage[noend]{algpseudocode}
\usepackage[colorlinks=true,linkcolor=blue!50!black,citecolor=blue!50!black,urlcolor=blue!50!black]{hyperref}
\usepackage[capitalise,nameinlink]{cleveref}

\definecolor{cmain}{HTML}{79619B}
\definecolor{crecall}{HTML}{246891}
\definecolor{cstd}{HTML}{25816D}
\definecolor{caccent}{HTML}{B94D33}
\tikzset{
  every picture/.append style={line join=round,line cap=round},
  ttl/.style={font=\footnotesize\bfseries},
  c1/.style={line width=1.1pt,crecall},
  c2/.style={line width=1.1pt,caccent,dash pattern=on 4pt off 2pt},
  c3/.style={line width=1.2pt,cstd,dash pattern=on 1pt off 1.6pt},
}

\newtheorem{theorem}{Theorem}[section]

\newaliascnt{lemma}{theorem}
\newtheorem{lemma}[lemma]{Lemma}
\aliascntresetthe{lemma}

\newaliascnt{corollary}{theorem}

\aliascntresetthe{corollary}

\newaliascnt{observation}{theorem}
\newtheorem{observation}[observation]{Observation}
\aliascntresetthe{observation}

\theoremstyle{definition}
\newaliascnt{definition}{theorem}
\newtheorem{definition}[definition]{Definition}
\aliascntresetthe{definition}

\newaliascnt{remark}{theorem}

\aliascntresetthe{remark}
\theoremstyle{plain}

\numberwithin{equation}{section}

\crefname{theorem}{Theorem}{Theorems}
\crefname{lemma}{Lemma}{Lemmas}
\crefname{corollary}{Corollary}{Corollaries}
\crefname{observation}{Observation}{Observations}
\crefname{definition}{Definition}{Definitions}
\crefname{remark}{Remark}{Remarks}

\newcommand{\bd}{\partial}

\title{Polynomial-Time Algorithm for $3$-Coloring of Circle Graphs}
\author{%
  Bartłomiej Lewandowski\thanks{
Supported by the Deutsche Forschungsgemeinschaft (DFG, German Research Foundation) grant number 559177164.}\\[8pt]
  Max Planck Institute for Informatics, Saarbr\"ucken, Germany.
}
\date{}

\begin{document}
\maketitle

\begin{abstract}
A circle graph is the intersection graph of a set of chords of a circle. We give a deterministic polynomial-time algorithm that finds a proper $3$-coloring of a circle graph or decides that none exists. 

\end{abstract}
\vfill
\paragraph{AI Disclosure.}\leavevmode 
The problem was solved in a chat with Astra~6.2, and all technical ideas of this paper come from Astra~6.2. In subsequent work with Astra~6.2, the author simplified the algorithm and its proof to the simple short combinatorial version presented here. Claude Opus~5.5 was used to prepare the initial version of this manuscript and to create the figures. All text and figures were later rewritten and reviewed by the author.
\newpage

\section{Introduction}\label{sec-introduction}

A \emph{circle graph} is the intersection graph of a set of chords of a circle: its vertices are the chords, and two chords are adjacent if they cross. Circle graphs can be recognized, and a chord representation can be computed, in time $O(n^2)$ by the algorithm of Spinrad~\cite{Spi94}, and in almost linear time by the algorithm of Gioan, Paul, Tedder and Corneil~\cite{GPTC14}. Coloring circle graphs is NP-complete in general, as shown by Garey, Johnson, Miller and Papadimitriou~\cite{GJMP80}, and Unger~\cite{Ung88} proved that $k$-coloring circle graphs is NP-complete for every fixed $k\ge4$. The remaining case, $3$-coloring, has a curious history. Unger~\cite{Ung92} claimed an algorithm with running time $O(n\log n)$, given a chord representation, but the extended abstract omits many details and refers to his thesis. Bachmann, Rutter and Stumpf~\cite{BRS24} showed an example of a circle graph on which the first step of Unger's algorithm, a reduction to a $3$-SAT formula, fails: the formula is satisfiable but the graph is not $3$-colorable. They concluded that $3$-coloring circle graphs should be considered an open problem. The question had also been raised by Dujmovi\'c and Wood~\cite{DW04}, and in the equivalent language of book embeddings with a fixed vertex order~\cite{BRS24}. See~\cite{AGLS26} for this history and more details.

Recently, Ajaykrishnan~E~S, Ganian, Lokshtanov and Surianarayanan~\cite{AGLS26} gave an algorithm that solves list $3$-coloring on circle graphs in time $n^{O(\log n)}$ \cite[Theorem~3.1]{AGLS26}. We show that the problem is in P.

\begin{theorem}\label{thm-main}
There is a deterministic algorithm that, given $n$ chords of a circle with distinct endpoints and a list $L(x)\subseteq\{1,2,3\}$ for each chord $x$, finds in polynomial time a proper list coloring of the circle graph, or decides that none exists. For a circle graph given by its vertices and edges, the same holds after a chord representation has been computed in time $O(n^2)$~\cite{Spi94}.
\end{theorem}

We did not try to optimize the running time of the algorithm. Instead, we focused on the simplicity of the algorithm and of its proof, and on a clear presentation.

\section{Technical overview}\label{sec-overview-v1}

Circle graphs have an equivalent combinatorial presentation: a \emph{chord word} is a word in which every letter, called a \emph{chord}, occurs exactly twice, and its circle graph has the chords as vertices, two chords being adjacent, or \emph{crossing}, if their occurrences alternate, as in $x\cdots y\cdots x\cdots y$. Reading the endpoints of a chord representation in clockwise order gives such a word, and every circle graph arises in this way. We work with chord words throughout. The input is a chord word $w$ of length $2n$ and a list $L(x)\subseteq\{1,2,3\}$ for every chord $x$, and we look for a proper list coloring, in which crossing chords receive different colors.

An \emph{interval} is a set of consecutive positions of $w$, and the \emph{boundary chords} of an interval are the chords that occur exactly once in it. A natural algorithm is a dynamic program over intervals that remembers, for each interval, the colors of its boundary chords. The trouble is that an interval can have exponentially many proper colorings of its boundary chords: if no two of its $k$ boundary chords cross, all $3^k$ colorings are proper. We do not know how to avoid this for arbitrary colorings. Instead, we show that it suffices to look for colorings that can be built in a structured way, and for those the interfaces are small.

We may assume that $n$ is a power of two. The \emph{blocks} are the binary intervals: $[1,2n]$, its two halves, their halves, and so on down to single positions. Any two blocks are disjoint or nested. An interval $I$ is \emph{good} for a coloring if for every block $U\subseteq I$ and every block $V$ disjoint from $I$, all chords with one occurrence in $U$ and one in $V$ have the same color. A \emph{merge tree} is a complete bracketing of $w$: a binary tree whose leaves are the single positions, whose root is $[1,2n]$, and in which every internal node is the concatenation of its two children, which are adjacent intervals. A merge tree is unrelated to the hierarchy of blocks. Its nodes are arbitrary intervals, and it is chosen separately for each coloring, while the blocks are fixed in advance and serve only to define good intervals. A merge tree is \emph{good} for a coloring if all of its nodes are good for it. We show that every proper $3$-coloring has this additional structure. It is stated formally as \cref{thm-structure}.

\begin{theorem}[Structure theorem, informal]\label{thm-overview-structure}
For every proper $3$-coloring $c$ of a chord word, there is a merge tree that is good for $c$.
\end{theorem}

Hence a chord word with lists has a proper list coloring if and only if it has a proper list coloring $c$ together with a merge tree that is good for $c$, and our algorithm searches for such a pair. The key point is that good merge trees can be merged. If a coloring has good merge trees of two adjacent intervals $X$ and $Y$, that is, complete bracketings of $X$ and of $Y$ all of whose nodes are good for it, and $XY$ is good for it as well, then the two trees joined under the new root $XY$ form a good merge tree of $XY$. So good merge trees can be built from shorter intervals to longer ones, and this is what makes a dynamic program over intervals possible in the first place. The merge tree depends on the coloring. In particular, the tree of blocks need not be good. For example, in the word $abab$ with $a$ and $b$ of different colors, both halves $ab$ are blocks, and the two chords with one occurrence in each half have different colors, so neither half is good, while the middle interval $ba$ is good.

The structure pays off because good intervals have small interfaces. The blocks that are maximal inside or outside an interval number at most $2\log_2(2n)$. We show that an interval has at most $3^{6\log_2(2n)}=n^{O(1)}$ proper colorings of its boundary chords for which it is good (\cref{thm-states}). The algorithm processes intervals by increasing length and tries every split of every interval. For each interval $I$, the algorithm stores proper list colorings of the chords touching $I$ for which $I$ is good. Among those that agree on the boundary, it keeps only one representative. This suffices because any two such colorings are compatible with exactly the same colorings of the remaining chords (\cref{obs-exchange}).

The proof of the structure theorem builds the merge tree greedily. Starting with the single positions, which are good, we repeatedly merge any two adjacent intervals whose union is good. The main lemma, \cref{lem-adjacent}, guarantees that such a merge is always possible as long as at least two intervals remain. Its proof relies on the following observation.

\begin{observation}[{see \cite[Observation~3.5]{AGLS26}}]\label{obs-overview-agls}
If every chord of a set $F$ crosses every chord of a set $G$, then in every proper $3$-coloring, $F$ or $G$ is monochromatic.
\end{observation}

Ajaykrishnan~E~S et al.~\cite{AGLS26} use this observation algorithmically. Their algorithm repeatedly applies this observation, with at most six branches at each step, to obtain polynomially many fully separated instances. Each splits into two independent recursive subinstances on at most $\lceil 3n/4\rceil$ vertices, yielding running time $n^{O(\log n)}$. We use the observation only once, in the existence proof of the structure theorem.

\section{Preliminaries}\label{sec-preliminaries}

\paragraph{Circle graphs and chord words.}
Let $\mathcal{C}$ be a set of $n\ge1$ chords of a circle with $2n$ distinct endpoints. We cut the circle at a point that is not an endpoint and read the endpoints in clockwise order. This numbers them $1,\dots,2n$, and writing at each position the name of its chord gives the \emph{chord word} of $\mathcal{C}$, a word of length $2n$ in which every chord occurs exactly twice. Two chords \emph{cross} if their occurrences alternate, that is, if they occur in the order $x\cdots y\cdots x\cdots y$ or $y\cdots x\cdots y\cdots x$. The \emph{circle graph} of the chord word has the chords as vertices and the crossing pairs as edges. Every graph that is the intersection graph of a set of chords arises in this way, and for a graph given by its vertices and edges, Spinrad's algorithm~\cite{Spi94} decides in time $O(n^2)$ whether it is a circle graph and, if it is, computes a chord word of it. The algorithm of Gioan, Paul, Tedder and Corneil~\cite{GPTC14} does so in almost linear time. From now on, the input is a chord word.

\paragraph{List colorings.}
Each chord $x$ has a \emph{list} $L(x)\subseteq\{1,2,3\}$. For a set $S$ of chords, a map $c\colon S\to\{1,2,3\}$ is a \emph{proper list coloring} of $S$ if $c(x)\in L(x)$ for every $x\in S$ and $c(x)\ne c(y)$ for every two crossing chords $x,y\in S$. Two colorings \emph{agree} on a set of chords if they are defined and equal on every chord of the set.

\paragraph{The number of chords.}
We assume that $n$ is a power of two, and we write
\[
2n=2^h,\qquad\text{that is,}\qquad h=\log_2(2n).
\]
This is without loss of generality, because attaching a path to one vertex of a circle graph keeps it a circle graph and does not change its list $3$-colorability.


\paragraph{Intervals.}
An \emph{interval} is a nonempty set $[a,b]=\{a,a+1,\dots,b\}$ of positions with $1\le a\le b\le 2n$. Intervals do not wrap around the cut point. For intervals $X=[a,m]$ and $Y=[m+1,b]$ we write $XY=[a,b]$, and call the pair $(X,Y)$ a \emph{split} of $XY$. A chord \emph{touches} an interval $I$ if at least one of its endpoints lies in $I$. It is an \emph{inner chord} of $I$ if both endpoints lie in $I$, and a \emph{boundary chord} of $I$ if exactly one does. Symbol $\bd I$ denotes the set of boundary chords of $I$. A chord \emph{joins} two disjoint sets of positions if it has one endpoint in each. If $(X,Y)$ is a split, then the chords joining $X$ and $Y$ are boundary chords of both $X$ and $Y$, and every boundary chord of $XY$ is a boundary chord of $X$ or of $Y$.

\paragraph{Blocks.}
The \emph{blocks} are the binary intervals
\[
B_{d,k}=\bigl[(k-1)2^{h-d}+1,\;k\,2^{h-d}\bigr]\qquad\text{for }0\le d\le h\text{ and }1\le k\le 2^d .
\]
The block $B_{d,k}$ has \emph{depth} $d$. Blocks of depth $d$ partition $[1,2n]$ into $2^d$ intervals of length $2^{h-d}$. For $d<h$, the \emph{children} of $B_{d,k}$ are its two halves $B_{d+1,2k-1}$ and $B_{d+1,2k}$, and $B_{d,k}$ is their \emph{parent}. So the blocks form a complete binary tree of height $h$ with root $B_{0,1}=[1,2n]$, whose leaves are the single positions.

\begin{observation}\label{obs-blocks}
Two blocks are disjoint or one contains the other, and there are $2^{h+1}-1=4n-1$ blocks.
\end{observation}

\begin{proof}
Let $d\le d'$. Every block of depth $d'$ is contained in exactly one block of depth $d$, namely its ancestor, and is disjoint from the other blocks of depth $d$. There are $\sum_{d=0}^{h}2^d=2^{h+1}-1$ blocks.
\end{proof}

\paragraph{Good intervals.}
The following definition is the central one of this paper.

\begin{definition}\label{def-good}
Let $I$ be an interval and $c$ a coloring defined on $\bd I$. The interval $I$ is \emph{good} for $c$ if for every block $U\subseteq I$ and every block $V$ disjoint from $I$, all chords joining $U$ and $V$ have the same color under $c$. A \emph{good boundary coloring} of $I$ is a coloring $\sigma\colon\bd I\to\{1,2,3\}$ such that crossing chords of $\bd I$ have different colors under $\sigma$ and $I$ is good for $\sigma$.
\end{definition}

A chord joining a block inside $I$ and a block disjoint from $I$ is a boundary chord of $I$, so whether $I$ is good depends only on the colors of $\bd I$. A single position is good for every coloring, since only one chord meets it, and $[1,2n]$ is good for every coloring, since no block is disjoint from it. Lists do not play a role in the definition of a good boundary coloring.

\paragraph{Merge trees.}
A \emph{merge tree} is a rooted binary tree $T$ whose nodes are intervals, such that the root is $[1,2n]$, the leaves are the $2n$ single positions, and every other node $I$ has two children $X$ and $Y$ with $I=XY$. A merge tree is \emph{good} for a coloring $c$ if every node of $T$ is good for $c$.

Merge trees and the tree of blocks are different objects, and they play different roles. The tree of blocks is fixed once $n$ is fixed. It is used only to decide whether an interval is good.

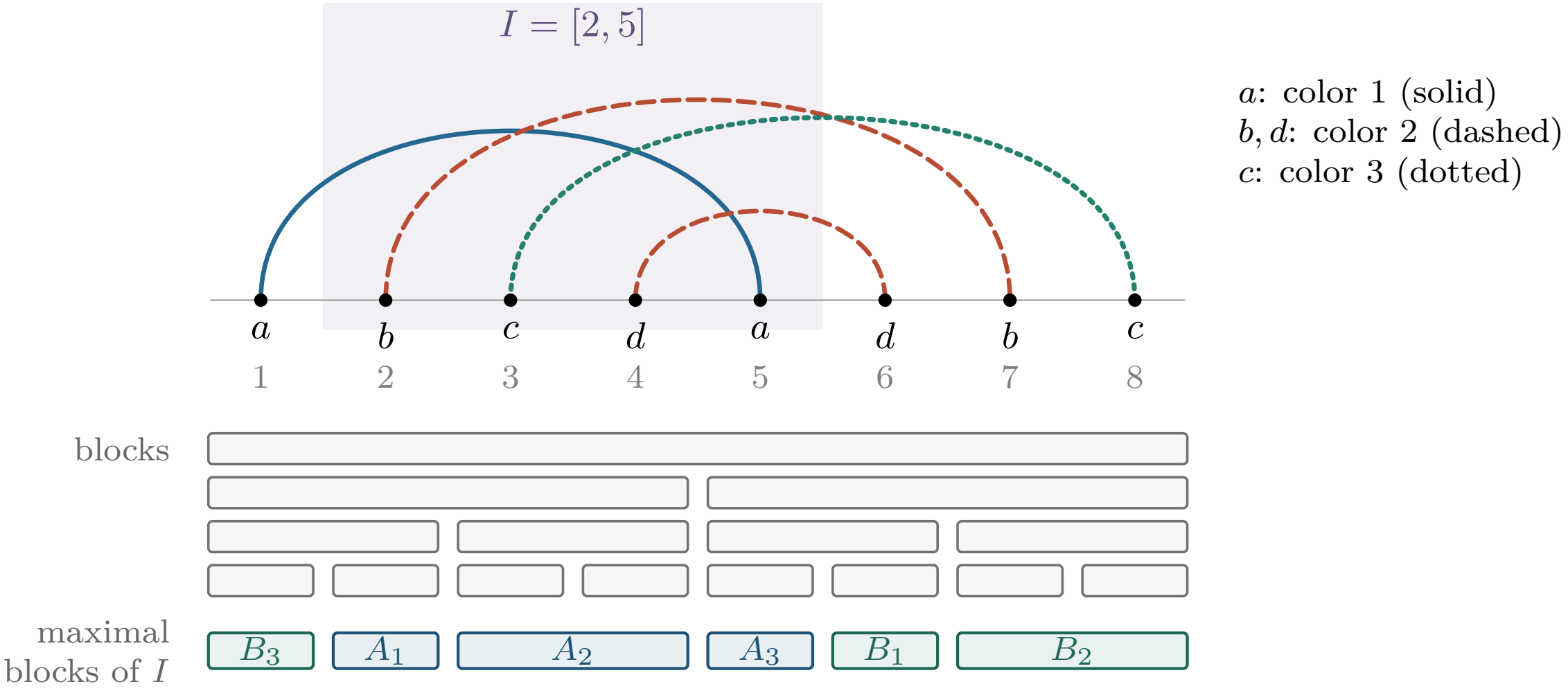
\begin{figure}[ht]
\centering
\resizebox{0.92\textwidth}{!}{%
\begin{tikzpicture}[font=\footnotesize,x=1.05cm,y=1cm]
\newcommand{\arcw}[4]{\draw[#4] (#1,0) .. controls (#1,#3) and (#2,#3) .. (#2,0);}
\fill[cmain!10] (1.5,-.25) rectangle (5.5,2.5);
\node[text=cmain!80!black,font=\footnotesize\bfseries] at (3.5,2.3) {$I=[2,5]$};
\draw[black!35] (.6,0)--(8.4,0);
\arcw{1}{5}{1.9}{c1}
\arcw{2}{7}{2.25}{c2}
\arcw{3}{8}{2.05}{c3}
\arcw{4}{6}{1.0}{c2}
\foreach \p/\l in {1/a,2/b,3/c,4/d,5/a,6/d,7/b,8/c}{\fill (\p,0) circle (1.6pt); \node[below] at (\p,-.05) {$\l$}; \node[below,text=black!50,font=\scriptsize] at (\p,-.42) {$\p$};}
\node[anchor=west,align=left,font=\scriptsize] at (8.7,1.4) {$a$: color $1$ (solid)\\$b,d$: color $2$ (dashed)\\$c$: color $3$ (dotted)};
\newcommand{\blk}[3]{\draw[black!55,line width=.6pt,rounded corners=1pt,fill=black!3] (#1-.42,#3-.13) rectangle (#2+.42,#3+.13);}
\node[anchor=east,font=\scriptsize,text=black!60] at (.4,-1.25) {blocks};
\blk{1}{8}{-1.25}
\blk{1}{4}{-1.62}\blk{5}{8}{-1.62}
\blk{1}{2}{-1.99}\blk{3}{4}{-1.99}\blk{5}{6}{-1.99}\blk{7}{8}{-1.99}
\foreach \p in {1,...,8}{\blk{\p}{\p}{-2.36}}
\node[anchor=east,font=\scriptsize,text=black!60,align=right] at (.4,-2.95) {maximal\\blocks of $I$};
\foreach \a/\b/\l in {2/2/A_1,3/4/A_2,5/5/A_3}{
  \draw[crecall!80!black,fill=crecall!10,line width=.7pt,rounded corners=1pt] (\a-.42,-3.1) rectangle (\b+.42,-2.8);
  \node[font=\scriptsize,text=crecall!80!black] at ({(\a+\b)/2},-2.95) {$\l$};}
\foreach \a/\b/\l in {6/6/B_1,7/8/B_2,1/1/B_3}{
  \draw[cstd!80!black,fill=cstd!10,line width=.7pt,rounded corners=1pt] (\a-.42,-3.1) rectangle (\b+.42,-2.8);
  \node[font=\scriptsize,text=cstd!80!black] at ({(\a+\b)/2},-2.95) {$\l$};}
\end{tikzpicture}}
\caption{The chord word $a\,b\,c\,d\,a\,d\,b\,c$ with the coloring $a\mapsto1$, $b\mapsto2$, $c\mapsto3$, $d\mapsto2$ (line styles), its blocks, and the maximal blocks of the interval $I=[2,5]$ (\cref{lem-maximal}). The boundary chords $a,b,c,d$ of $I$ join the pairs $(A_3,B_3)$, $(A_1,B_2)$, $(A_2,B_2)$ and $(A_2,B_1)$, which are all different, so $I$ is good for every coloring. The four chords join the blocks $[1,4]$ and $[5,8]$ with the colors $1,2,3,2$, so neither half of the word is good for this coloring. Nevertheless the coloring has a good merge tree, with the inner nodes $[2,3]$, $[4,5]$, $[2,5]$, $[2,6]$, $[2,7]$, $[1,7]$ and $[1,8]$.}
\label{fig-example}
\end{figure}

A merge tree is any way of building $[1,2n]$ from single positions by merging adjacent intervals. Its nodes are arbitrary intervals, which need not be blocks, and the merge trees that we use depend on the coloring. The tree of blocks is itself a merge tree, but in general it is not good: in the example of \cref{fig-example}, both halves of the word are bad, so no good merge tree contains them.

\section{The structure theorem}\label{sec-structure}

In this section we prove that every proper $3$-coloring has a good merge tree. Throughout, $c$ is a proper coloring of all chords with colors in $\{1,2,3\}$. Lists do not play a role in the proofs themselves. Two disjoint blocks form a \emph{mixed pair} if the chords joining them use at least two colors. By \cref{def-good}, an interval is good for $c$ if and only if there is no mixed pair $(U,V)$ with $U\subseteq I$ and $V$ disjoint from $I$.

The number three enters the proof of the structure theorem only through the following observation of Ajaykrishnan~E~S, Ganian, Lokshtanov and Surianarayanan~\cite[Observation~3.5]{AGLS26}, which they state for two disjoint nonempty families of chords that cross each other completely. We include its one-line proof.

\begin{lemma}[Two crossing families]\label{lem-families}
Let $F$ and $G$ be sets of chords such that every chord of $F$ crosses every chord of $G$. Then in every proper coloring, the sets of colors used on $F$ and on $G$ are disjoint. In particular, in a proper $3$-coloring, $F$ and $G$ do not both use two or more colors.
\end{lemma}

\begin{proof}
A color used on a chord of $F$ and on a chord of $G$ would give two crossing chords of the same color.
\end{proof}

The heart of the proof is the following lemma. It says that a partition of the word into good intervals can always be coarsened by one merge.

\begin{lemma}[Adjacent merge]\label{lem-adjacent}
Let $I_1,\dots,I_m$ be intervals, in this order from left to right, that partition $[1,2n]$, with $m\ge2$, and suppose that each of them is good for $c$. Then for some $i\in[m-1]$, the union $I_iI_{i+1}$ is good for $c$.
\end{lemma}

\begin{proof}
For $i\in[m-1]$, call the place between $I_i$ and $I_{i+1}$ the \emph{gap} $i$, and say that a block \emph{spans} gap $i$ if it contains positions on both sides of it. If $m=2$, then $I_1I_2=[1,2n]$ is good. So let $m\ge3$, and suppose for a contradiction that $I_iI_{i+1}$ is bad for every $i\in[m-1]$. Then for every $i$ there is a mixed pair $(U_i,V_i)$ with $U_i\subseteq I_iI_{i+1}$ and $V_i$ disjoint from $I_iI_{i+1}$. We first locate these blocks.
\begin{itemize}
\item The block $U_i$ spans gap $i$. Otherwise $U_i$ would be contained in $I_i$ or in $I_{i+1}$. That interval is disjoint from $V_i$, so it would be bad. Since $U_i\subseteq I_iI_{i+1}$, it spans no other gap.
\item The block $V_i$ spans at least one gap. Otherwise $V_i$ would be contained in a single interval $I_k$ with $k\notin\{i,i+1\}$, and $I_k$ is disjoint from $U_i$, so $I_k$ would be bad. Since $V_i$ is an interval disjoint from $I_iI_{i+1}$, it lies either entirely to the left of $I_i$, and then it spans only gaps in $[1,i-2]$, or entirely to the right of $I_{i+1}$, and then it spans only gaps in $[i+2,m-1]$.
\end{itemize}
We say that gap $i$ \emph{points left} or \emph{points right} according to the side on which $V_i$ lies. No position lies to the left of $I_1$, so gap $1$ points right. Similarly gap $m-1$ points left. Hence there is an $i\in[m-2]$ such that gap $i$ points right and gap $i+1$ points left.

Consider the four blocks $V_{i+1}$, $U_i$, $U_{i+1}$, $V_i$. The gaps they span form nonempty subsets of $[1,i-1]$, $\{i\}$, $\{i+1\}$ and $[i+2,m-1]$, respectively. These sets are pairwise disjoint. Two of the blocks cannot intersect: by \cref{obs-blocks} they would be nested, and the larger one would span every gap spanned by the smaller one. So the four blocks are pairwise disjoint intervals. A block that spans a gap contains the two positions next to it, so of two disjoint blocks, the one spanning gaps further to the left lies further to the left. Therefore the four blocks appear in the word in the order
\[
V_{i+1},\quad U_i,\quad U_{i+1},\quad V_i .
\]
Let $F$ be the set of chords joining $U_i$ and $V_i$, and $G$ the set of chords joining $U_{i+1}$ and $V_{i+1}$. The endpoints of a chord of $F$ and a chord of $G$ alternate, so every chord of $F$ crosses every chord of $G$. Since both pairs are mixed, $F$ and $G$ both use at least two colors. This contradicts \cref{lem-families}.
\end{proof}

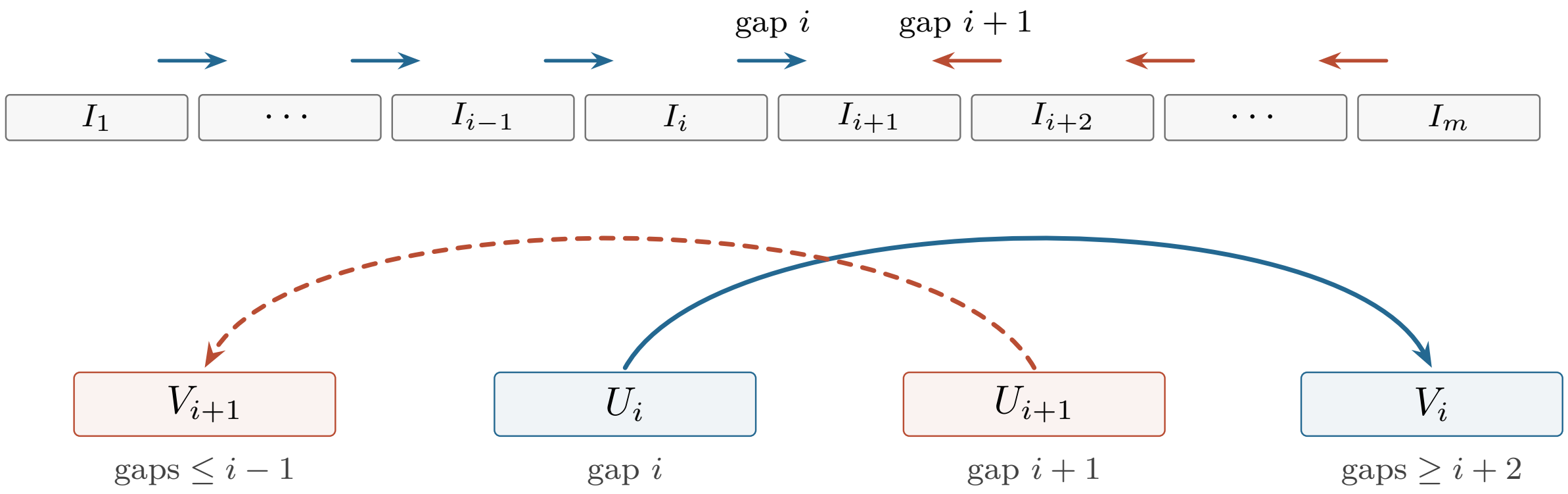
\begin{figure}[ht]
\centering
\resizebox{0.95\textwidth}{!}{%
\begin{tikzpicture}[x=1cm,y=1cm,font=\small]
\foreach \a/\b/\l in {0/1.6/I_1,1.7/3.3/{},3.4/5.0/I_{i-1},5.1/6.7/I_i,6.8/8.4/I_{i+1},8.5/10.1/I_{i+2},10.2/11.8/{},11.9/13.5/I_m}{
  \draw[black!55,fill=black!3,rounded corners=1pt] (\a,2.6) rectangle (\b,3.0);
  \node[font=\scriptsize] at ({(\a+\b)/2},2.8) {$\l$};}
\node at (2.5,2.8) {$\cdots$}; \node at (11.0,2.8) {$\cdots$};
\foreach \x in {1.65,3.35,5.05,6.75}{\draw[crecall,line width=.9pt,-{Stealth[length=2mm]}] (\x-.3,3.3)--(\x+.3,3.3);}
\foreach \x in {8.45,10.15,11.85}{\draw[caccent,line width=.9pt,-{Stealth[length=2mm]}] (\x+.3,3.3)--(\x-.3,3.3);}
\node[font=\scriptsize] at (6.75,3.62) {gap $i$};
\node[font=\scriptsize] at (8.45,3.62) {gap $i+1$};
\foreach \x/\l/\t/\c in {0.6/V_{i+1}/{\text{gaps}\le i-1}/caccent,4.3/U_i/{\text{gap } i}/crecall,7.9/U_{i+1}/{\text{gap } i+1}/caccent,11.4/V_i/{\text{gaps}\ge i+2}/crecall}{
  \filldraw[fill=\c!7,draw=\c,rounded corners=1.5pt] (\x,0) rectangle ++(2.3,.56);
  \node at (\x+1.15,.28){\(\l\)};
  \node[below=1.5pt,font=\scriptsize,black!75] at (\x+1.15,0){\(\t\)};}
\draw[crecall,line width=1.15pt,-{Stealth[length=2.2mm]}] (5.45,.6) .. controls (6.3,2.1) and (11.75,2.1) .. (12.55,.6);
\draw[caccent,line width=1.15pt,dashed,-{Stealth[length=2.2mm]}] (9.05,.6) .. controls (8.2,2.1) and (2.6,2.1) .. (1.75,.6);
\end{tikzpicture}}
\caption{The proof of \cref{lem-adjacent}. Top: the gaps between the good intervals point toward the outside block of their witness pair; somewhere a gap that points right is followed by a gap that points left. Bottom: the witness pairs $(U_i,V_i)$ (solid) and $(U_{i+1},V_{i+1})$ (dashed) of these two gaps, and below each block the gaps it spans. The four blocks are disjoint and appear in this order, so every chord of one pair crosses every chord of the other.}
\label{fig-merge}
\end{figure}

We can now state and prove the equivalent formulation of list $3$-coloring.

\begin{theorem}[Structure theorem]\label{thm-structure}
Let $c$ be a proper coloring of all chords with colors in $\{1, 2,3\}$. Then there is
a merge tree that is good for $c$. Moreover, every sequence of merges of
adjacent intervals with good unions, starting from the single positions, can
be continued to a merge tree that is good for $c$.
\end{theorem}

\begin{proof}
Fix $c$ as in the statement, and consider any sequence of merges
of adjacent intervals with good unions, starting from the single
positions. Single positions are good for $c$, and each merge
creates another good interval.

If at least two parts remain, \cref{lem-adjacent} provides two
adjacent parts whose union is good. Merge them and repeat.
Each merge reduces the number of parts by one, so the sequence
extends to $2n-1$ merges in total, ending with
$\{[1,2n]\}$.

In the completed sequence, make every merged union the parent
of the two intervals that formed it. This gives a merge tree
all of whose nodes are good for $c$. Taking the initial sequence
to be empty also proves the first assertion.
\end{proof}

In the example of \cref{fig-example}, merging the leftmost possible pair at each step produces the good merge tree listed in the caption. Neither half of the word is a node of a good merge tree for this coloring, since both halves are bad. A dynamic program that follows the fixed hierarchy of blocks would therefore miss this coloring. The algorithm of \cref{sec-algorithm} tries every split instead.

\section{Good intervals have few boundary colorings}\label{sec-states}

In this section we show that a good interval has only polynomially many good boundary colorings. 

\begin{theorem}\label{thm-states}
Every interval $I\ne[1,2n]$ has at most $3^{6h}$ good boundary colorings, where $h=\log_2(2n)$.
\end{theorem}

For the rest of this section we fix an interval $I=[a,b]\ne[1,2n]$. The positions outside $I$ form an arc of the circle, which we read in clockwise order starting right after $I$: first $b+1,\dots,2n$, then $1,\dots,a-1$. A \emph{maximal block} of $I$ is a block that is maximal under inclusion among the blocks contained in $I$, or maximal under inclusion among the blocks disjoint from $I$.

\begin{lemma}[Maximal blocks]\label{lem-maximal}
The maximal blocks of $I$ partition $[1,2n]$, and there are at most $2h$ of them. Every block contained in $I$ lies in a maximal block contained in $I$, and every block disjoint from $I$ lies in a maximal block disjoint from $I$. Consequently, $I$ is good for a coloring $c$ if and only if for every maximal block $A\subseteq I$ and every maximal block $B$ disjoint from $I$, all chords joining $A$ and $B$ have the same color under $c$.
\end{lemma}

\begin{proof}
By \cref{obs-blocks}, the blocks containing a given block form a chain under inclusion. So a block $U\subseteq I$ lies in the largest block of its chain that is contained in $I$, which is a maximal block. Likewise for blocks disjoint from $I$. Single positions are blocks, so every position lies in a maximal block. Two different maximal blocks are not nested, so they are disjoint by \cref{obs-blocks}. Hence the maximal blocks partition $[1,2n]$, and the maximal block containing a block $U\subseteq I$ is contained in $I$, likewise outside $I$.

To count the maximal blocks, say that a block \emph{meets both sides} if it is neither contained in $I$ nor disjoint from $I$. The root block $[1, 2n]$ meets both sides, since $I\ne[1,2n]$. Such a block contains two neighboring positions, one in $I$ and one outside, and hence one of the at most two places where $I$ begins and ends. Blocks of the same depth are disjoint, the root is the only block of depth $0$, and single positions do not meet both sides, so the number \(t\) of blocks that meet both sides satisfies \(t\leq1+2(h-1)=2h-1\). The parent of a block that meets both sides also meets both sides, and so does the parent of a maximal block: it contains the maximal block, and by maximality it is not on the same side of $I$. So the maximal blocks and the $t-1$ blocks other than the root that meet both sides are all among the $2t$ children of the blocks that meet both sides, and there are at most $2t-(t-1)=t+1\le2h$ maximal blocks.

The last statement follows, since a chord joining blocks $U\subseteq I$ and $V$ disjoint from $I$ joins the maximal blocks containing $U$ and $V$, which lie in $I$ and outside $I$, respectively, and since maximal blocks are blocks.
\end{proof}

We number the maximal blocks contained in $I$ from left to right as $A_1,\dots,A_r$, and the maximal blocks disjoint from $I$ in the clockwise order above as $B_1,\dots,B_s$. By \cref{lem-maximal}, $r+s\le 2h$. Each maximal block disjoint from $I$ lies within $b+1,\dots,2n$ or within $1,\dots,a-1$, so it is a set of consecutive positions in the clockwise order. Hence a position that comes earlier in this order lies in a block $B_j$ with a smaller or equal index. Every boundary chord of $I$ joins some $A_i$ and some $B_j$, and we say that it \emph{lies in the pair} $(i,j)$.

\begin{lemma}[One color is a staircase]\label{lem-staircase}
Let $F\subseteq\bd I$ be a set of chords no two of which cross. Then the pairs in which the chords of $F$ lie can be ordered so that the first index never decreases and the second never increases. In particular, the chords of $F$ lie in at most $r+s-1\le 2h-1$ pairs.
\end{lemma}

\begin{proof}
Order the chords of $F$ by their endpoints in $I$. If $x$ comes before $y$ in this order, then the endpoints of $x$ and $y$ in $I$ appear in this order, and since $x$ and $y$ do not cross, the endpoint of $y$ outside $I$ comes before the endpoint of $x$ in the clockwise order starting after $I$. So along the order of $F$, the first index never decreases and the second never increases. Consecutive chords in different pairs increase the first index or decrease the second, which can happen at most $(r-1)+(s-1)$ times.
\end{proof}

\begin{figure}[ht]
\centering
\resizebox{0.95\textwidth}{!}{%
\begin{tikzpicture}[x=1cm,y=1cm,font=\footnotesize]
\foreach \x/\w/\i in {0/3/1,3.16/4.7/2,8.02/3/3}{
\filldraw[fill=crecall!7,draw=crecall!65] (\x,0) rectangle ++(\w,.4);
\node at (\x+\w/2,.2){\(A_{\i}\)};}
\foreach \x/\w/\i in {0/1.9/3,2.06/5/2,7.22/3.8/1}{
\filldraw[fill=cstd!7,draw=cstd!65] (\x,-1.03) rectangle ++(\w,-.4);
\node at (\x+\w/2,-1.23){\(B_{\i}\)};}
\foreach \a/\b in {.65/.61,2.28/2.87,3.75/4.06,5.55/5.94,7.27/8.31,10/10.3}{
\draw[caccent,line width=1.05pt] (\a,0)--(\b,-1.03);
\fill[caccent] (\a,0) circle(1.7pt) (\b,-1.03) circle(1.7pt);}
\draw[crecall,-{Stealth}] (0,.6)--(11.02,.6) node[right,font=\scriptsize]{inside $I$};
\draw[cstd!80!black,-{Stealth}] (11.02,-1.62)--(0,-1.62) node[left,font=\scriptsize]{outside $I$};
\node[ttl] at (5.5,-2.25) {(a) six chords of one color};
\begin{scope}[xshift=13.3cm,yshift=-1.55cm]
\foreach \i in {1,2,3}{\node at (-.4,3.5-\i){\(A_{\i}\)}; \node at (\i-.5,3.35){\(B_{\i}\)};}
\foreach \i/\j in {1/3,1/2,2/2,2/1,3/1}{\fill[caccent!25] (\j-1,3-\i) rectangle ++(1,1);}
\draw[black!45] (0,0) grid (3,3);
\draw[caccent,line width=1.1pt,-{Stealth}] (2.5,2.5)--(1.5,2.5)--(1.5,1.5)--(.5,1.5)--(.5,.5);
\node[ttl] at (1.5,-.7) {(b) the pairs they join};
\end{scope}
\end{tikzpicture}}
\caption{\Cref{lem-staircase}. (a) The inside of $I$ (top, read from left to right) and the outside (bottom, read clockwise from the end of $I$, which is from right to left in the drawing) face each other. Chords of one color do not cross, so their endpoints move to the right on both rows. (b) The six chords lie in the pairs $(1,3)$, $(1,2)$, $(2,2)$, $(2,1)$, $(3,1)$, which form a staircase.}
\label{fig-staircase}
\end{figure}
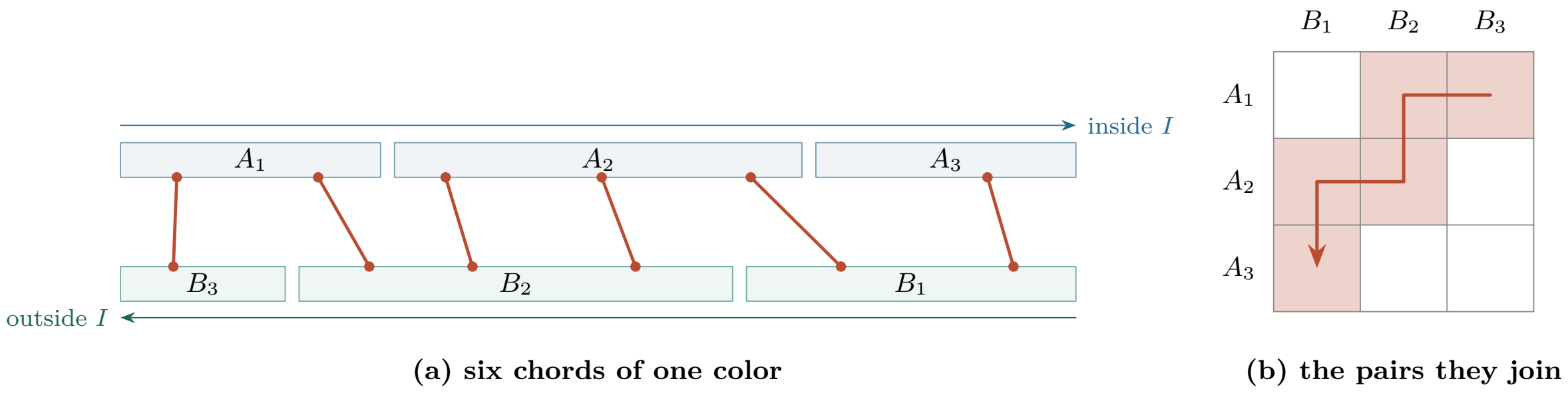

\begin{proof}[Proof of \cref{thm-states}]
Let $\sigma$ be a good boundary coloring of $I$. For each color $t$, the boundary chords of color $t$ do not cross, so by \cref{lem-staircase} they lie in at most $2h-1$ pairs. Every boundary chord has a color, so the pairs containing at least one boundary chord, which we call \emph{occupied}, number at most $3(2h-1)<6h$. Which pairs are occupied depends only on the chords and on $I$, not on $\sigma$. By \cref{lem-maximal}, $\sigma$ gives all chords in an occupied pair the same color, so $\sigma$ is determined by one color for each occupied pair. Hence there are at most $3^{6h}$ good boundary colorings. If $I$ has no good boundary coloring, the bound holds trivially.
\end{proof}

\noindent \emph{Example.} For the interval $I=[2,5]$ of \cref{fig-example}, the four boundary chords occupy four different pairs, so goodness imposes no restriction, and the good boundary colorings are the $12$ proper colorings of $\{a,b,c,d\}$. For $I=[1,4]$, the maximal blocks are $[1,4]$ and $[5,8]$, all four chords lie in one pair, and since $a$ and $b$ cross, $[1,4]$ has no good boundary coloring.

\section{The algorithm}\label{sec-algorithm}

By \cref{thm-structure}, it suffices to search for a proper list coloring together with a good merge tree. The algorithm does this by dynamic programming over intervals. For each interval $I$, the algorithm computes a table $T(I)$ of proper list colorings of the chords touching $I$ for which
$I$ is good, keeping at most one representative for each
restriction to $\partial I$. The following exchange principle
shows that one representative suffices.

\begin{observation}[Exchange principle]\label{obs-exchange}
Let $c$ be a proper list coloring of all chords, let $I$ be an interval, and let $s$ be a proper list coloring of the chords touching $I$ that agrees with $c$ on $\bd I$. Let $c'$ be obtained from $c$ by giving every inner chord of $I$ its color under $s$. Then $c'$ is a proper list coloring of all chords, which agrees with $s$ on the chords touching $I$ and with $c$ on all other chords.
\end{observation}

\begin{proof}
The coloring $c'$ respects the lists, since $c$ and $s$ do, and the last statement holds by construction. Let $x$ and $y$ be crossing chords. If neither of them is an inner chord of $I$, their colors did not change. Otherwise we may assume that $x$ is an inner chord of $I$. One endpoint of $y$ lies strictly between the two endpoints of $x$, hence in $I$, so $y$ touches $I$. Then $c'(x)=s(x)$, and $c'(y)=s(y)$, either because $y$ is an inner chord of $I$ or because $y\in\bd I$, where $s$ and $c$ agree. Since $s$ is proper on the chords touching $I$, we get $c'(x)\ne c'(y)$.
\end{proof}

The tables are combined as follows. Let $(X,Y)$ be a split of an interval $I$. A chord touches $I$ if and only if it touches $X$ or $Y$, and it touches both $X$ and $Y$ if and only if it joins $X$ and $Y$. So let $s$ be a coloring of the chords touching $X$ and $s'$ a coloring of the chords touching $Y$, and suppose that $s$ and $s'$ agree on the chords joining $X$ and $Y$. Then there is exactly one coloring of the chords touching $I$ that agrees with $s$ and with $s'$, namely the coloring $s\cup s'$ that gives the chords touching $X$ their colors under $s$ and the other chords touching $I$ their colors under $s'$. \Cref{alg-main} loops over the splits $(X,Y)$ of $I$ and the pairs $(s,s')\in T(X)\times T(Y)$. Each such pair gives at most one candidate $s\cup s'$ for $T(I)$.

\begin{algorithm}[ht]
\caption{List $3$-coloring of the circle graph of a chord word}\label{alg-main}
\begin{algorithmic}[1]
\For{every interval $I$, in order of increasing length}
  \If{$I=\{p\}$ and $x$ is the chord with an endpoint at $p$}
    \State $T(I)\gets\{\,x\mapsto t : t\in L(x)\,\}$
  \Else
    \State $T(I)\gets\emptyset$
    \For{every split $(X,Y)$ of $I$, every $s\in T(X)$ and every $s'\in T(Y)$}
      \If{$s$ and $s'$ agree on the chords joining $X$ and $Y$}
        \State $u\gets s\cup s'$ \Comment{a coloring of the chords touching $I$}
        \If{$u$ is a proper list coloring, $I$ is good for $u$, and no coloring in $T(I)$ agrees with $u$ on $\bd I$}
          \State add $u$ to $T(I)$
        \EndIf
      \EndIf
    \EndFor
  \EndIf
\EndFor
\State \Return the coloring in $T([1,2n])$ if this table is nonempty, and ``no coloring'' otherwise
\end{algorithmic}
\end{algorithm}

\begin{theorem}\label{thm-algorithm}
Given a chord word with $n$ chords and lists $L(x)\subseteq\{1, 2, 3\}$, \cref{alg-main} returns a proper list coloring of all chords if one exists, and reports that none exists otherwise. Its running time is $O(n^4\cdot 3^{18h})=O(n^{4+18\log_23})$, where $h=\log_2(2n)$.
\end{theorem}

\begin{proof}
\emph{Soundness.} For a single position the table consists of proper list colorings of the one chord touching it, and every coloring added later is a proper list coloring of the chords touching its interval. Every chord touches $[1,2n]$, so a returned coloring is a proper list coloring of all chords.

\emph{Completeness.} Let $c$ be a proper list coloring of all chords. By \cref{thm-structure} there is a merge tree that is good for $c$. We show by induction from the leaves that for every node $I$ of this tree, $T(I)$ contains a coloring that agrees with $c$ on $\bd I$. For a single position with chord $x$, the coloring $x\mapsto c(x)$ belongs to $T(I)$, since $c(x)\in L(x)$. Now let $I$ be a node with children $X$ and $Y$, so that $I=XY$. Both are shorter than $I$, so their tables are final when $I$ is processed, and by induction there are $s\in T(X)$ and $s'\in T(Y)$ that agree with $c$ on $\bd X$ and on $\bd Y$, respectively. The chords joining $X$ and $Y$ belong to $\bd X\cap\bd Y$, so $s$ and $s'$ agree on them, and the algorithm forms $u=s\cup s'$ when it considers the split $(X,Y)$ and the pair $(s,s')$.

We apply \cref{obs-exchange} twice. Let $c_1$ be obtained from $c$ by recoloring the inner chords of $X$ according to $s$, and let $c_2$ be obtained from $c_1$ by recoloring the inner chords of $Y$ according to $s'$. The second application is valid because $c_1$ agrees with $c$, and hence with $s'$, on $\bd Y$: a boundary chord of $Y$ has an endpoint in $Y$, so it is not an inner chord of $X$. Thus $c_2$ is a proper list coloring of all chords. It agrees with $s'$ on the chords touching $Y$ and with $s$ on the other chords touching $X$. Since $s$ and $s'$ agree on the chords joining $X$ and $Y$, it agrees with $u$ on all chords touching $I$. Hence $u$ is a proper list coloring of the chords touching $I$. Every boundary chord of $I$ is a boundary chord of $X$ or of $Y$, so $u$ agrees with $c$ on $\bd I$. Since $I$ is good for $c$ and goodness depends only on the colors of $\bd I$, the interval $I$ is good for $u$. So either $u$ is added to $T(I)$, or $T(I)$ already contains a coloring that agrees with $u$, and hence with $c$, on $\bd I$. This completes the induction. For the root, $\bd[1,2n]=\emptyset$, so $T([1,2n])$ is nonempty and the algorithm returns a coloring.

\emph{Running time.} Let $M=3^{6h}$. For an interval $I\ne[1,2n]$, the colorings in $T(I)$ have pairwise different restrictions to $\bd I$, and each restriction is a good boundary coloring of $I$. By \cref{thm-states}, $|T(I)|\le M$. Moreover $|T([1,2n])|\le1$, since $\partial [1, 2n] = \emptyset$, so the empty coloring is its only boundary coloring. There are fewer than $(2n)^3$ pairs of an interval and a split, and for each of them at most $M^2$ pairs $(s,s')$. For one such pair, testing agreement and forming $u$ take $O(n)$ time. Testing that $u$ is proper takes $O(n^2)$ time. Testing goodness from \cref{def-good} takes $O(n^3)$ time, since there are at most $(4n)^2$ pairs of blocks by \cref{obs-blocks} and $O(n)$ chords to inspect for each, and comparing $u$ with the at most $M$ colorings in $T(I)$ takes $O(nM)$ time. Since $M=3^{6\log_2(2n)}=(2n)^{6\log_2 3}\ge n^2$, the cost per pair is $O(nM)$, and the total running time is $O(n^3M^2\cdot nM)=O(n^4M^3)=O(n^4\cdot3^{18h})=O(n^{4+18\log_23})$.
\end{proof}

\begin{proof}[Proof of \cref{thm-main}]
If the circle graph is given by its vertices and edges, we first compute a chord word in time $O(n^2)$ by Spinrad's algorithm~\cite{Spi94}. Proper list colorings of the graph and of the chords are the same. By \cref{thm-algorithm}, \cref{alg-main} runs in polynomial time.
\end{proof}

\end{document}